\pdfoutput=1
\documentclass[10pt,twocolumn,letterpaper]{article}
\usepackage[letterpaper,margin=0.6in,footskip=30pt]{geometry}
\usepackage[utf8]{inputenc}
\usepackage[T1]{fontenc}
\usepackage{amsmath}
\usepackage[condensed,math]{iwona}
\DeclareEncodingSubset{TS1}{iwonac}{0}

\usepackage{siunitx}
\DeclareSIUnit{\ohm}{\ensuremath{\Omega}}
\usepackage[table,dvipsnames]{xcolor}
\usepackage{graphicx}
\usepackage{multirow}
\usepackage{booktabs}
\usepackage[font=normalsize,labelfont=bf,labelsep=period,justification=justified,singlelinecheck=false,skip=6pt]{caption}
\usepackage[numbers,super,sort&compress]{natbib}
\usepackage[hidelinks]{hyperref}
\hypersetup{pdftitle={Mentaid OS: a declarative architecture for wearable embedded systems},pdfauthor={Thilina S. Ambagahawaththa, Yasser Khan}}
\newcommand{\cn}[1]{\texttt{#1}}

\begin{document}
\twocolumn[{
\begin{center}
{\Large
\textbf{Mentaid OS: a declarative architecture for wearable embedded systems}
}
\end{center}

\textit{Thilina S. Ambagahawaththa}$^{a,b,c}$, \textit{Yasser Khan}$^{a,b,c,*}$
\\\\
$^{a}$ Ming Hsieh Department of Electrical and Computer Engineering, University of Southern California, Los Angeles, CA 90089, USA \\
$^{b}$ The Institute for Technology and Medical Systems (ITEMS), Keck School of Medicine, University of Southern California, Los Angeles, CA 90089, USA \\
$^{c}$ Alfred E. Mann Department of Biomedical Engineering, University of Southern California, Los Angeles, CA 90089, USA \\
$^{*}$ Corresponding author. Email: yasser.khan@usc.edu
\\

\section*{Abstract}
Wearable health research needs devices that combine sensing, stimulation, storage and wireless links, but rewriting the firmware that ties them together for each experiment repeatedly consumes researchers' resources. Declaring the experiment, instead of programming it, solves this problem. Here we report Mentaid OS, an embedded framework in which a researcher declares an experiment in three files: one for the device and its data, one for the phone interface and one for the timeline. The build checks the files against each other and against the board, then generates Zephyr firmware that runs the experiment on the device without a host. In bench tests on an nRF5340 wearable, nine faulty configurations were rejected before compilation. The framework used \SI{48}{\kilo\byte} more flash and \SI{46}{\kilo\byte} more RAM than a hand-written equivalent, and adding an optical pulse sensor then took 56 configuration lines, \SI{13}{\kilo\byte} of flash and no C code. A schedule combining electrodermal and optical sensing, impedance sweeps, iontophoresis into a test load and phone control completed 42 of 42 actions. Such a framework lets researchers put their resources into new experiments instead of firmware.

\vspace{0.6em}\noindent Keywords: Embedded firmware $|$ Declarative configuration $|$ Build-time composition $|$ Code generation $|$ Wearable devices $|$ Zephyr RTOS
\vspace{1.5em}
}]

\section*{Introduction}\label{sec:introduction}

Wearable research platforms now combine several kinds of sensing with stimulation, local storage, wireless links and autonomous operation \cite{ray2019biointegrated,khan2016monitoring,khan2020frontier}. Research on stress and mental health is one example. Markers of stress include skin conductance, heart-rate variability and cortisol \cite{khan2024onstress,ferdoushi2026cortisol}, and wearable devices built for this research range from optical sensing of dermal activity to transistor-based sensing of lithium \cite{hassan2026optodermal,islam2025lithium}. Each device on such a platform has its own interface, sampling rate, timing and data format. The firmware that joins drivers to acquisition, data routing, storage, communication and control \cite{patel2015iot,akdur2018modeling} is therefore specific to one experiment, and it can need substantial revision when a device or a procedure changes. Research platforms such as SHIMMER, BITalino and EmotiBit integrate multimodal physiological sensing with wireless streaming and local recording \cite{burns2010shimmer,guerreiro2013bitalino,montgomery2023emotibit}. A study that needs another combination of devices, or another procedure, still needs firmware work.

Several layers of existing software address parts of the problem. Embedded operating systems give constrained devices scheduling, drivers and component models; TinyOS with nesC, Contiki and RIOT are examples \cite{levis2005tinyos,gay2003nesc,dunkels2004contiki,baccelli2018riot}. Zephyr adds a uniform sensor interface, publish and subscribe messaging and asynchronous input and output \cite{zephyrSensors2026,zephyrZbus2026,zephyrRtio2026}. These are building blocks. None of them states what an experiment consists of.

Model-driven and configuration-driven tools raise the description above application code. ThingML generates code for heterogeneous targets from a modeling language, and DiaSuite generates programming and deployment support from a description of sensing, computing and control \cite{harrand2016thingml,bertran2014diasuite}. F Prime generates component code and topology from its FPP language \cite{bocchino2022fpp}, and Edge Impulse generates embedded libraries from a signal-processing and learning pipeline \cite{banbury2023edgeimpulse,edgeimpulseDeploy2026}. Closest to this work, ESPHome validates a YAML description, selects components, generates C++ and builds firmware whose automations run on the device, and since 2025 it supports Nordic nRF52 devices through Zephyr \cite{esphomeArchitecture2026,esphomeExternalComponents2026,esphomeAutomations2026,esphome2025nrf52}. Mongoose OS generates typed configuration from YAML schemas \cite{mongooseConfig2026}, and AUTOSAR Classic configures and generates automotive basic software from standardized descriptions \cite{autosar_classic_platform}. Flow-based tools compose applications as graphs: Node-RED and Bonsai at run time on a host \cite{clerissi2018nodered,noderedAbout2026,lopes2015bonsai}, and Node-RED MCU Edition by transforming flows at build time into JavaScript for microcontrollers \cite{hoddie2025noderedmcu}. In neuroscience, Bpod and pyControl run researcher-defined state machines on a microcontroller \cite{sanworks_bpod_wiki,akam2022pycontrol}, and Open Ephys and Dareplane compose acquisition and closed-loop modules on a host computer \cite{siegle2017openephys,dold2025dareplane}. Declarative configuration, generated firmware and automation that runs on the device are therefore established (Table~\ref{tab:positioning}).

What these systems leave open is the research experiment as the thing that is described and checked as a whole. An experiment on a wearable is more than a list of components. It names the sensing and stimulation functions and the devices that provide them, says which data are recorded and which are shown on a phone, and says what starts and stops when. These parts refer to each other. When they are written in separate places, their mismatches surface late: at link time, on the bench or on a participant's wrist.

Here we present Mentaid OS, an embedded framework built on Zephyr in which the experiment is the unit of composition at build time. A researcher writes three contracts: for the device and its data (Profile), for the phone interface (Mobile) and for the timeline (Schedule). The build validates each contract, cross-validates the three, resolves them against the board and the supported device implementations, and generates firmware in which the experiment runs on the device without a connected host or an interpreter. We describe the contracts, the build and the runtime that the generated bindings connect to, and then evaluate the framework on an nRF5340 wearable in eleven groups of bench experiments. The evaluation concerns the behavior of the software and the system. Sensors faced test loads, no human participants were involved, and we make no hard real-time claim.

{\renewcommand{\arraystretch}{1.13}
\begin{table*}[t]
\centering
\caption{Mentaid OS among representative systems, compared by what is composed, how it is authored and where the result runs. The entries describe the documented emphasis of each system; they do not mean that a feature is absent elsewhere. MCU, microcontroller.}
\label{tab:positioning}
\small
\setlength{\tabcolsep}{5pt}
\begin{tabular}{@{}p{0.18\linewidth}p{0.34\linewidth}p{0.24\linewidth}p{0.17\linewidth}@{}}
\toprule
\textbf{System} & \textbf{What is composed, and when} & \textbf{How it is authored} & \textbf{Runs on} \\
\midrule
TinyOS, nesC \cite{levis2005tinyos,gay2003nesc} & Components wired statically into firmware & Component-oriented code & MCU \\
ThingML, DiaSuite \cite{harrand2016thingml,bertran2014diasuite} & Code or programming support generated from a model & Modeling language & MCU, distributed \\
F Prime \cite{bocchino2022fpp} & Components, ports and topology, generated & FPP modeling language & Embedded targets \\
Edge Impulse \cite{banbury2023edgeimpulse} & Signal-processing and learning pipeline, generated & Web pipeline & MCU \\
Node-RED, Bonsai \cite{clerissi2018nodered,lopes2015bonsai} & Dataflow graph, at run time & Visual or reactive flow & Host or edge computer \\
Node-RED MCU Edition \cite{hoddie2025noderedmcu} & Exported flow, transformed at build time & Visual flow & MCU (JavaScript) \\
Bpod, pyControl \cite{sanworks_bpod_wiki,akam2022pycontrol} & Behavioral state machine, loaded by a host & MATLAB or Python task & MCU \\
Open Ephys, Dareplane \cite{siegle2017openephys,dold2025dareplane} & Acquisition and processing modules, at run time & Plugins and host modules & Host computer \\
ESPHome \cite{esphomeArchitecture2026,esphomeAutomations2026} & Components and automations, validated and generated at build time & YAML & MCU \\
AUTOSAR Classic \cite{autosar_classic_platform} & Runtime environment and basic software, generated & Standardized system descriptions & Automotive controllers \\
\textbf{Mentaid OS} & \textbf{One experiment: capabilities and devices, data paths, recording, phone interface and timeline, cross-validated and generated at build time} & \textbf{Three JSONC contracts} & \textbf{MCU} \\
\bottomrule
\end{tabular}
\end{table*}
}

\begin{figure*}[tp]
\noindent\makebox[\textwidth][c]{\includegraphics[width=183mm]{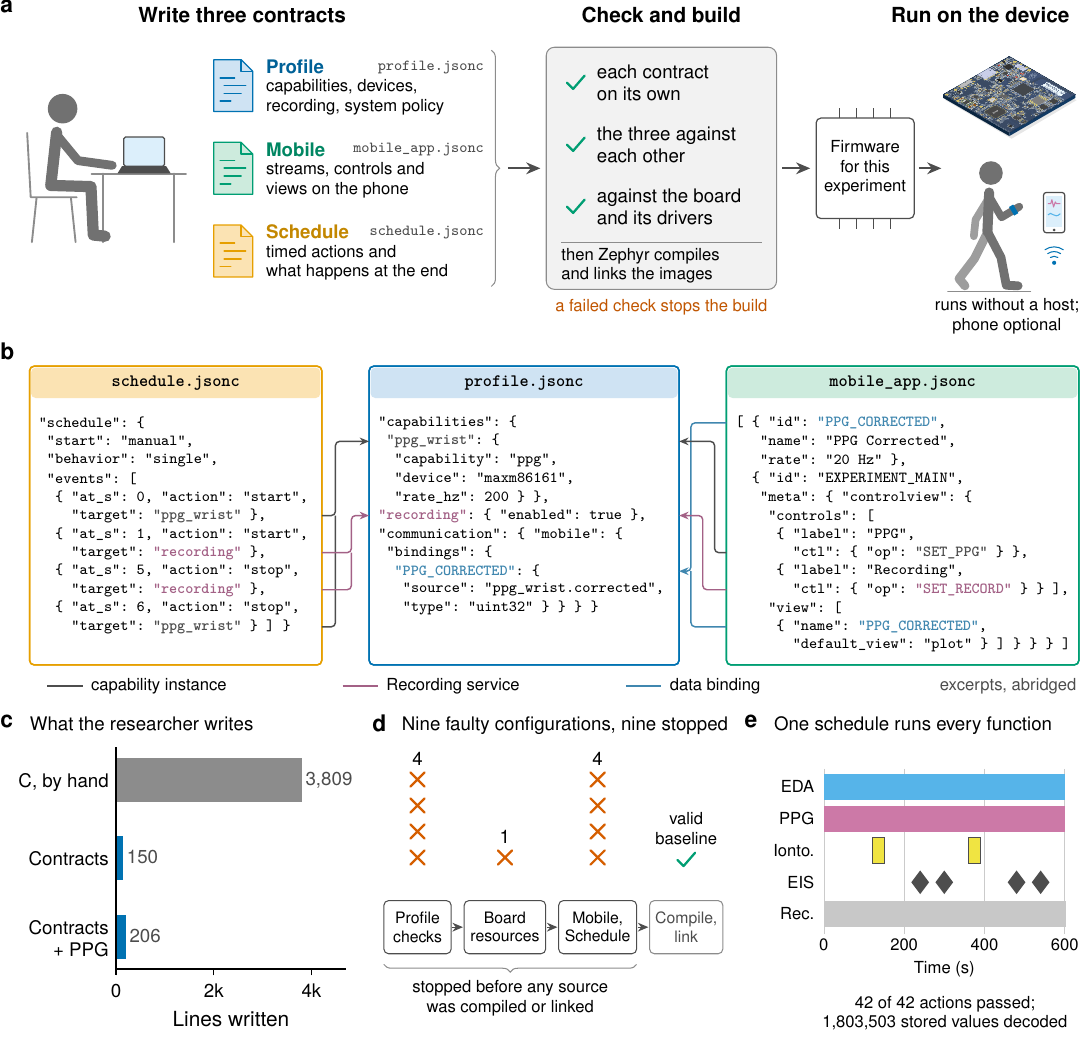}}
\caption{\textbf{One experiment, three contracts, one firmware image.} \textbf{a}, Concept. A researcher writes three files that describe the device and its data (Profile), the phone interface (Mobile) and the timeline (Schedule). The build checks them and generates firmware for that experiment, which then runs on the wearable without a host. \textbf{b}, Abridged contracts of an experiment with one PPG sensor. Colored names are defined in the Profile and used by the other two contracts; arrowheads point to the definition. \textbf{c}--\textbf{e}, Three results, repeated from later figures. \textbf{c}, Lines written for a \SI{200}{\hertz} EDA experiment integrated by hand in C and declared in contracts, and for the same experiment with a PPG sensor added (Fig.~\ref{fig:cost}d). The two approaches are not equivalent programs; see the text. \textbf{d}, Nine configurations with one fault each, placed at the stage of the build that stopped them (Fig.~\ref{fig:build}b). \textbf{e}, The schedule of the full-load experiment (Fig.~\ref{fig:fullload}b). Diamonds mark the start of impedance sweeps. EDA, electrodermal activity; PPG, photoplethysmography; EIS, electrochemical impedance spectroscopy; Ionto., iontophoresis; Rec., recording.}
\label{fig:concept}
\end{figure*}

\section*{Results}\label{sec:results}

\subsection*{Three contracts describe one experiment}

An experiment in Mentaid OS is written as three JSON files with comments (JSONC), each with its own responsibility (Fig.~\ref{fig:concept}a). The Profile, \cn{profile.jsonc}, describes what the device is and does: capability instances, the devices and board resources they are bound to, acquisition rates, triggers and execution queues, processing, recording groups, storage, wireless communication and system policy. The Mobile contract, \cn{mobile\_app.jsonc}, describes what a researcher sees and controls on a phone: streams, controls and views. The Schedule, \cn{schedule.jsonc}, describes time: when the experiment starts, which actions run at which offsets, how many cycles repeat and what happens at the end. The build requires all three files, even when a service is switched off.

A capability instance has a name chosen by the researcher, such as \cn{ppg\_wrist}, and the rest of the experiment refers to that name. The instance is bound to a supported device and to board resources that carry platform names (for example \cn{ext\_i2c}) in place of microcontroller pins, so one capability type can be used several times with different devices. Each instance publishes typed data products under stable names such as \cn{ppg\_wrist.corrected}. Recording groups, phone bindings and processing stages select these products by name and do not depend on the device behind them.

The contracts refer to one another through these names and do not repeat definitions (Fig.~\ref{fig:concept}b). In the example, the Profile declares \cn{ppg\_wrist} and binds its corrected output to the phone under \cn{PPG\_CORRECTED}. The Mobile contract gives that binding a label, a delivery rate and a plot. The Schedule starts and stops \cn{ppg\_wrist} and the Recording service without knowing which sensor is involved. Supplementary Listings~S1 to S6 give longer excerpts, Supplementary Fig.~S2 shows a complete example, and Supplementary Table~S2 lists what each contract owns.

\begin{figure*}[tp]
\noindent\makebox[\textwidth][c]{\includegraphics[width=183mm]{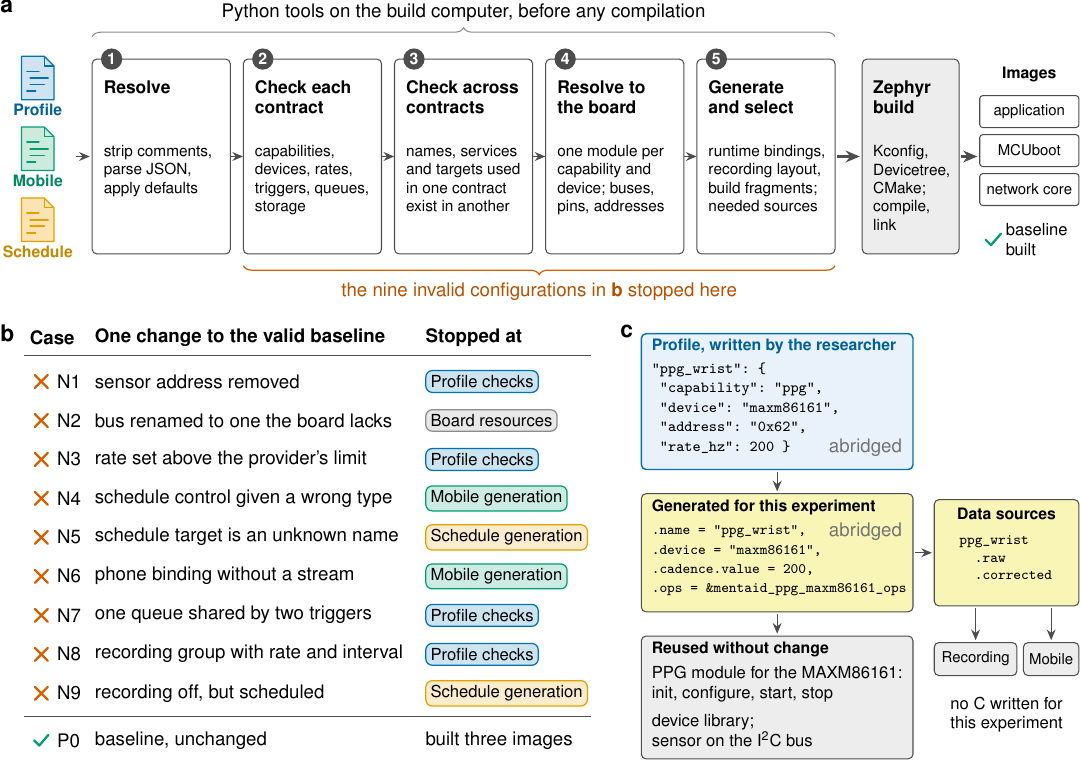}}
\caption{\textbf{The build checks the contracts and generates the firmware.} \textbf{a}, Build pipeline. Python tools process the contracts in five stages on the build computer; Zephyr then configures, compiles and links the images. The first failed check ends the build. \textbf{b}, Nine configurations that differ from a valid baseline (P0) by one fault each, with the stage that reported the fault. All nine stopped before any source was compiled or linked. Diagnostics are in Supplementary Table~S15. \textbf{c}, One binding from declaration to device. The Profile entry (top, abridged) leads to a generated instance (middle) that points to a reusable module and device library (bottom) and registers two data sources that Recording and Mobile select by name.}
\label{fig:build}
\end{figure*}

\subsection*{The build checks the contracts together and generates the firmware}

Mentaid OS treats the contracts as inputs to the build and not as parameters read at run time. Realizing software from a higher-level description is established practice in model-driven embedded development \cite{akdur2018modeling,herrera2014complex}; here it is applied to a whole experiment. Python tools on the build computer process the contracts in five stages before any source is compiled (Fig.~\ref{fig:build}a). The first stage strips comments, parses the files and applies defaults. The second checks each contract for structure and meaning, including supported capabilities and devices, rates, triggers, queues and storage. The third checks across contracts that every referenced name, service and scheduled target exists and is enabled. The fourth resolves each capability and device to a module and to buses, pins and addresses that the board provides. The fifth generates the artifacts of this experiment. The stages run in order and the first error ends the build.

The generated artifacts are small. They hold the runtime bindings of the experiment (one instance record per capability, with its cadence, context and table of operations), the layout of its recordings, its phone and schedule tables, and the configuration fragments that tell Zephyr which reusable sources to compile. Zephyr's own build then configures, compiles and links the application, bootloader and network-core images \cite{zephyrBuildSystem,zephyrDevicetreeKconfig}. The firmware therefore combines generated bindings with selected, unchanged components; it is not generated as a whole. The device carries neither the contracts nor Python.

Figure~\ref{fig:build}c follows one binding. A Profile entry of about a dozen lines selects a PPG capability on a MAXM86161 sensor and names its bus, address, pins and rate (Supplementary Listing~S1). The build emits an instance that points to the reusable PPG module for that sensor and registers the two data products of the instance. Recording and Mobile then refer to those products by name. No C was written for the experiment. The checks establish that a configuration is supported and consistent with the board. They do not prove that deadlines are met, that shared resources are free of contention or that storage suffices for a given duration.

\subsection*{Nine faulty configurations stopped before compilation}

We tested rejection with one valid configuration and nine variants, each with one fault (Fig.~\ref{fig:build}b). The baseline, P0, combined a BME280 environmental capability, Recording and phone control of the schedule, and built all three images. Each of N1 to N9 changed one element: a missing address, a bus the board does not have, a rate above the limit declared for the device, a wrong control type, an unknown schedule target, a phone binding without a stream, a queue shared by two triggers, a recording group with both a rate and an interval, and a schedule that targets Recording while Recording is disabled. All nine stopped before any source was compiled or linked: four in the checks of the Profile, one when resources were resolved against the board, and four when the Mobile and Schedule tables were generated. Three of them (N5, N6 and N9) are inconsistencies between contracts that no single file reveals. Each diagnostic names the offending entry (Supplementary Table~S15). The nine cases are examples and not a complete test of the validator. Because the build reports the first error, each case isolates one rule.

\begin{figure*}[tp]
\noindent\makebox[\textwidth][c]{\includegraphics[width=183mm]{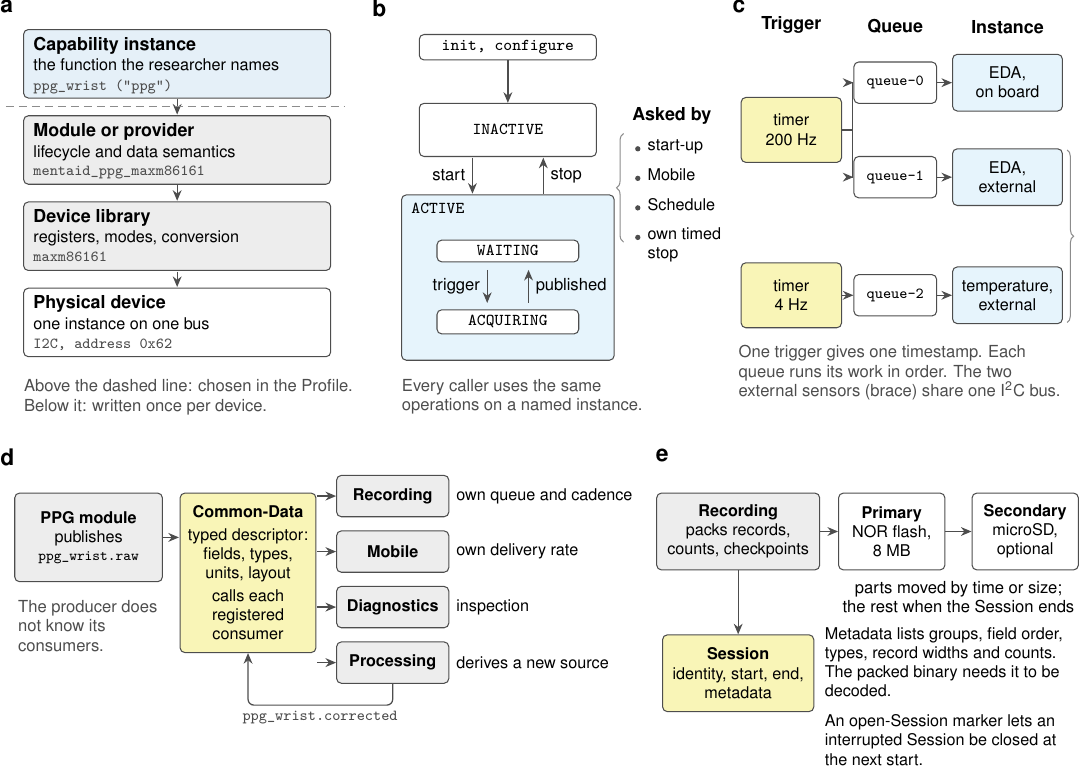}}
\caption{\textbf{The runtime that every experiment shares.} \textbf{a}, A capability instance is bound at build time to a module, which adapts a device library to the common lifecycle and data conventions. Names of the PPG example are in gray. \textbf{b}, Lifecycle of a sensing capability. WAITING and ACQUIRING are substates of ACTIVE. \textbf{c}, Triggers and queues, drawn for the multi-rate experiment: one \SI{200}{\hertz} trigger releases two EDA instances in separate queues, and a \SI{4}{\hertz} trigger releases a temperature sensor. \textbf{d}, Typed publication. A module publishes a named source; Common-Data calls each registered consumer, and a processing stage can publish a derived source. \textbf{e}, Recording and storage. Records go to a primary store and, where configured, on to a secondary store; Session metadata describes the packed binary.}
\label{fig:runtime}
\end{figure*}

\subsection*{A shared runtime keeps device code behind one interface}

The generated bindings connect the experiment to a runtime that is the same for every experiment (Fig.~\ref{fig:runtime}). A capability names a function, such as PPG sensing or iontophoresis, independently of hardware. A module, or provider, adapts one device to that function and to the lifecycle and data conventions of the framework, and a device library below it handles registers and conversion (Fig.~\ref{fig:runtime}a). This follows the long-standing separation of an interface from its implementation \cite{parnas1972modules,panunzio2014separation}. Researchers choose among supported capabilities and devices in the Profile. Adding an unsupported device is developer work below that line.

Every capability implements the same operations: initialize, configure, start, stop and, where the framework dispatches acquisition, acquire (Fig.~\ref{fig:runtime}b). Keeping a configured instance apart from its active operation follows practice in embedded data loggers \cite{brown2023dataloggers}. Start-up code, phone controls, scheduled actions and a capability's own timed stop all use these operations on a named instance, so no service calls device-specific functions. Acquisition is released by named triggers and executed in named queues (Fig.~\ref{fig:runtime}c). A trigger is a timer or a data-ready line and defines the event and its timestamp, so the framework supports both time-triggered and event-triggered activation, two established models for embedded systems \cite{kopetz1993responsive,pop2002mixed,hill2000system_conference}. A queue runs the released work in order. Instances that share a trigger and a queue run one after another for each event; instances on different queues are not ordered with respect to each other. Pending timer releases are bounded, so missed deadlines are counted and do not accumulate. Queues order execution only. They do not isolate processor time, buses or faults.

Data leave a module as typed publications (Fig.~\ref{fig:runtime}d). A descriptor gives the fields, types, units and layout of each source, and Common-Data, a router of registered consumers, calls each consumer with a view of the payload. The arrangement follows the publish and subscribe pattern, which decouples producers from consumers, and typed data-centric models, which separate the representation of data from the applications that consume them \cite{eugster2003publishsubscribe,pardo2003dds}. Recording, Mobile, diagnostics and processing each take what they need and keep their own policy. Recording queues records for storage, Mobile delivers at its own rate, and a processing stage can publish a derived source that is consumed in the same way. Starting or stopping a recording therefore does not start or stop sensing, and a phone that disconnects does not own the state of the experiment.

Recording writes packed binary records whose layout is generated from the Profile, together with Session metadata that lists groups, field order, types, record widths and counts (Fig.~\ref{fig:runtime}e). The binary cannot be decoded without the metadata. Metadata and provenance are established concerns in the stewardship of scientific data \cite{wilkinson2016fair,moreau2011opm}; the format used here is specific to Mentaid OS. Active recording uses a primary store, here NOR flash. An optional secondary store, here a microSD card, receives closed parts of a recording at intervals and the remainder when the Session ends. Recovery of an interrupted Session at the next start is implemented but was not evaluated here.

\begin{figure*}[tp]
\noindent\makebox[\textwidth][c]{\includegraphics[width=183mm]{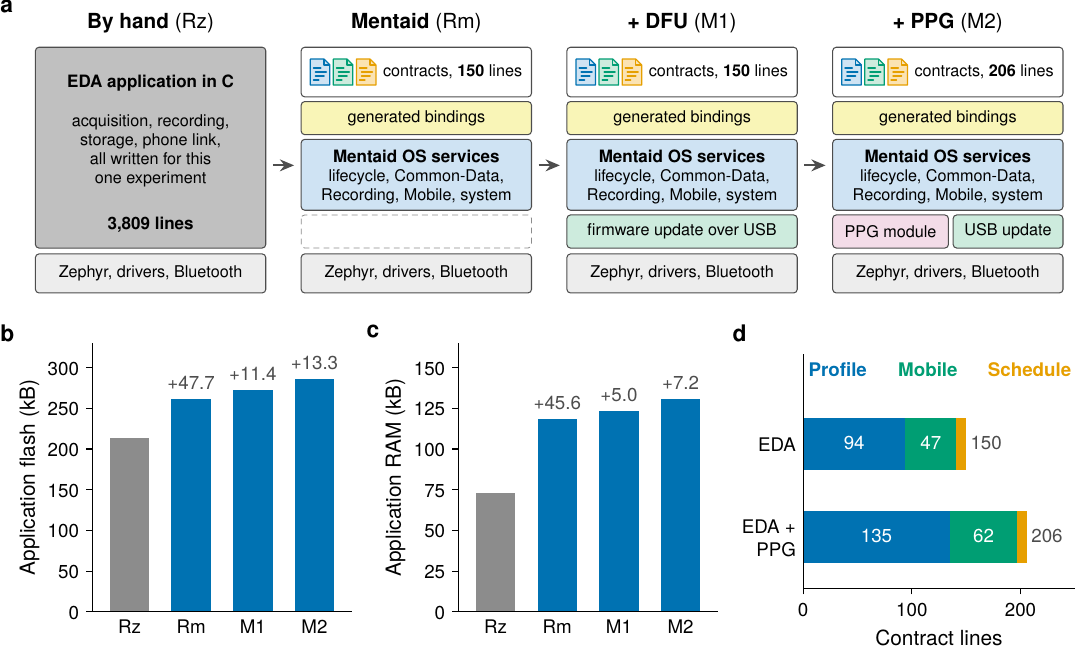}}
\caption{\textbf{What the framework costs and what a second sensor costs.} \textbf{a}, Four builds of one experiment. Rz integrates \SI{200}{\hertz} EDA acquisition, recording, storage and the phone link by hand in a Zephyr application. Rm declares the same experiment in three contracts. M1 adds firmware update over USB (DFU), and M2 adds a \SI{200}{\hertz} PPG capability. \textbf{b}, \textbf{c}, Flash (\textbf{b}) and RAM (\textbf{c}) used on the application core, from the linker output. Numbers give the increase over the build to the left; \SI{1}{\kilo\byte} is \SI{1000}{\byte}. The M1 figure excludes the separately linked bootloader. \textbf{d}, Lines in the three contracts, without blank lines and comments, before and after PPG is added.}
\label{fig:cost}
\end{figure*}

\subsection*{The framework costs 48 kB of flash, and a second sensor 13 kB}

To measure what the framework costs, we built the same \SI{200}{\hertz} electrodermal activity (EDA) experiment twice: by hand as a Zephyr application (Rz) and from contracts (Rm; Fig.~\ref{fig:cost}a). Both acquire EDA, record it, store it and stream it to the phone. Rz was first confirmed to work. With acquisition, recording and phone streaming running together, its two retained Sessions held 12,405 records over \SI{62.086}{\second} and 12,120 records over \SI{61.705}{\second}, with no queue drops or write errors. On the application core, Rz used \SI{213752}{\byte} of flash and \SI{73048}{\byte} of RAM, and Rm \SI{261472}{\byte} and \SI{118656}{\byte} (Fig.~\ref{fig:cost}b,c). The difference, \SI{47720}{\byte} of flash and \SI{45608}{\byte} of RAM, is 4.55 and 9.94 percentage points of the \SI{1}{\mebi\byte} and \SI{448}{\kibi\byte} of the core. It pays for lifecycle control, Common-Data, Sessions, phone bindings and system management, including functions this experiment did not use, so it is the cost for this workload and not a fixed overhead. The network-core image was identical in all builds.

Once that infrastructure is present, additions are cheap. Enabling firmware update over USB (M1) added \SI{11376}{\byte} of flash and \SI{5000}{\byte} of RAM to the application, apart from the separately linked bootloader (\SI{40364}{\byte}) and the smaller application region that the update scheme leaves. Adding a \SI{200}{\hertz} PPG capability with its recording group, phone stream and control (M2) added \SI{13256}{\byte} of flash and \SI{7240}{\byte} of RAM (Supplementary Table~S5).

The same step shows what a researcher writes (Fig.~\ref{fig:cost}d). The three contracts of the EDA experiment hold 150 lines, not counting blank lines and comments. Adding PPG took 56 more, 41 in the Profile and 15 in the Mobile contract, with no substantive change to the Schedule and no C. The hand-integrated application for the EDA experiment alone is 3,809 lines of C. The two are not equivalent programs, because Rm relies on reusable services that Rz writes out. The comparison describes what a researcher has to author. It does not measure development effort.

\begin{figure*}[tp]
\noindent\makebox[\textwidth][c]{\includegraphics[width=183mm]{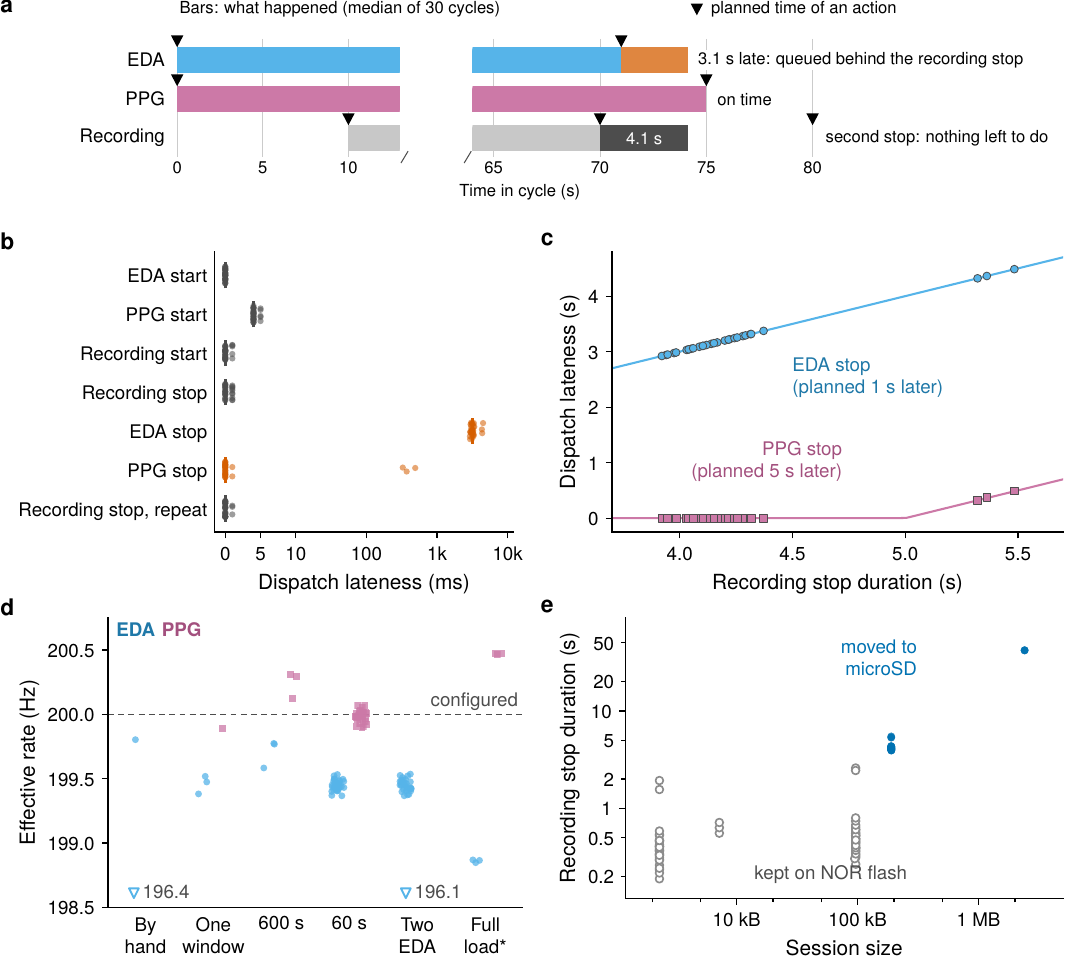}}
\caption{\textbf{Scheduled actions and acquisition across restarts.} \textbf{a}, One \SI{80}{\second} cycle of the repeated-cycle experiment. The time axis is broken between 13 and \SI{64}{\second}. The dark segment is the recording stop, which finalizes the Session; the orange segment is the time by which the EDA stop was late. \textbf{b}, Dispatch lateness of the seven actions of a cycle ($n = 30$ cycles each; bars, medians). The axis is linear up to \SI{10}{\milli\second} and logarithmic above. \textbf{c}, Lateness of the EDA stop and the PPG stop against the duration of the recording stop before them. Lines are not fits; they show the delay expected when actions run one after another. \textbf{d}, Effective rate of every Session with a \SI{200}{\hertz} stream, grouped by experiment: hand-integrated reference ($n = 2$), single windows of Rm, M1 and M2, three \SI{600}{\second} windows, 30 windows of \SI{60}{\second}, 30 windows with two EDA instances, and the full-load runs. The dashed line is the configured rate. Triangles are two Sessions below the axis range. *Full-load rates use the interval between the dispatch of sensor start and stop; all others use the Session duration. \textbf{e}, Duration of the recording stop against the size of the Session, for Sessions kept on NOR flash ($n = 63$) and Sessions moved to microSD at their end ($n = 33$).}
\label{fig:schedule}
\end{figure*}

\subsection*{Scheduled actions run in order, and each late action is explained by the one before it}

We ran EDA and PPG at \SI{200}{\hertz} under a schedule of ten \SI{80}{\second} cycles, after flashing, after a software reset and after a power cycle (30 cycles; Fig.~\ref{fig:schedule}a). Each cycle started both sensors, recorded for \SI{60}{\second}, stopped the recording, stopped EDA one second later and PPG five seconds later, and issued a second recording stop to test that the operation can be repeated safely. All 210 actions reported success, and all 30 Sessions were complete.

Of the 210 actions, 177 were dispatched within \SI{5}{\milli\second} of their planned times (Fig.~\ref{fig:schedule}b). The other 33 were the 30 EDA stops and three of the PPG stops, the two actions that follow the recording stop. Stopping a recording finalizes the Session and its storage, which took \SI{4258 \pm 403}{\milli\second} (mean $\pm$ s.d., $n = 30$), and the scheduler runs actions one at a time. The EDA stop planned one second later was therefore late by \SI{3259 \pm 403}{\milli\second}. The PPG stop was late in the three cycles in which finalization exceeded \SI{5}{\second}, by 327 to \SI{491}{\milli\second}. In every cycle the lateness equalled the duration of the preceding actions minus the planned gap, to within \SI{2}{\milli\second} (Fig.~\ref{fig:schedule}c). The repeated recording stop returned at once (Supplementary Table~S9).

Finalization time depended on where the recording went (Fig.~\ref{fig:schedule}e). In the 63 Sessions of three experiments that stayed on NOR flash, the recording stop took a median of \SI{425}{\milli\second}. Where the Session was moved to microSD at its end, it took about \SI{4.3}{\second} for Sessions of \SI{190}{\kilo\byte} and \SI{41.8}{\second} for Sessions of \SI{2.4}{\mega\byte} (Supplementary Table~S11). A schedule should therefore place the recording stop after the actions that matter. Stimulation must not depend on a scheduled stop, and the iontophoresis capability carries its own timed stop for that reason.

\subsection*{Record counts repeat across restarts, with the timer-driven stream slightly below its configured rate}

Record counts were stable across restarts. In the 30 windows above, the retained records corresponded to \SI{199.450 \pm 0.041}{\hertz} for EDA and \SI{199.987 \pm 0.045}{\hertz} for PPG (records divided by Session duration; mean $\pm$ s.d.; Supplementary Table~S10). Three \SI{600}{\second} Sessions gave \SI{199.709 \pm 0.109}{\hertz} and \SI{200.244 \pm 0.105}{\hertz} (Supplementary Table~S8). A third experiment ran two EDA instances from one \SI{200}{\hertz} trigger in separate queues, together with a \SI{4}{\hertz} temperature sensor that shared the external I\textsuperscript{2}C bus with one of them. There, 78 of 78 actions passed, and the 30 windows held \SI{199.338 \pm 0.612}{\hertz} for the paired EDA stream and \SI{3.982 \pm 0.014}{\hertz} for temperature (Supplementary Tables~S6 and S7). One window was low in both streams (\SI{196.1}{\hertz} and \SI{3.92}{\hertz}) and coincided with a recording start that took \SI{1344}{\milli\second}. We kept it in the statistics and did not establish its cause.

EDA rates sat below the configured \SI{200}{\hertz} in every experiment, and PPG rates sat near or above it (Fig.~\ref{fig:schedule}d). The two streams are paced differently: PPG by the sample clock of the sensor, and EDA by a kernel timer. Part of the shortfall is not specific to the framework: the hand-integrated reference also ran below \SI{200}{\hertz}, at \SI{199.80}{\hertz} and \SI{196.42}{\hertz} in its two Sessions. Sessions of about \SI{60}{\second} recorded with Mentaid OS reached \SIrange{199.37}{199.54}{\hertz}, which is 28 to 40 records (0.23 to 0.32\%) fewer than \SI{200}{\hertz} would give over the Session (the one low window excepted), and the \SI{600}{\second} Sessions were 0.11 to 0.21\% short (Supplementary Table~S12). Under full load the shortfall was larger, as described below. We did not determine its cause. These rates come from counts and durations. The recordings carry no per-sample timestamps, so they do not measure jitter and cannot show where in a Session records are missing.

In all three experiments, values decoded independently from the binary files matched the exported tables: 1,423,379, 1,437,318 and 722,746 values. This shows that stored data are extracted consistently. It does not show that every sample was acquired.

\begin{figure*}[tp]
\noindent\makebox[\textwidth][c]{\includegraphics[width=183mm]{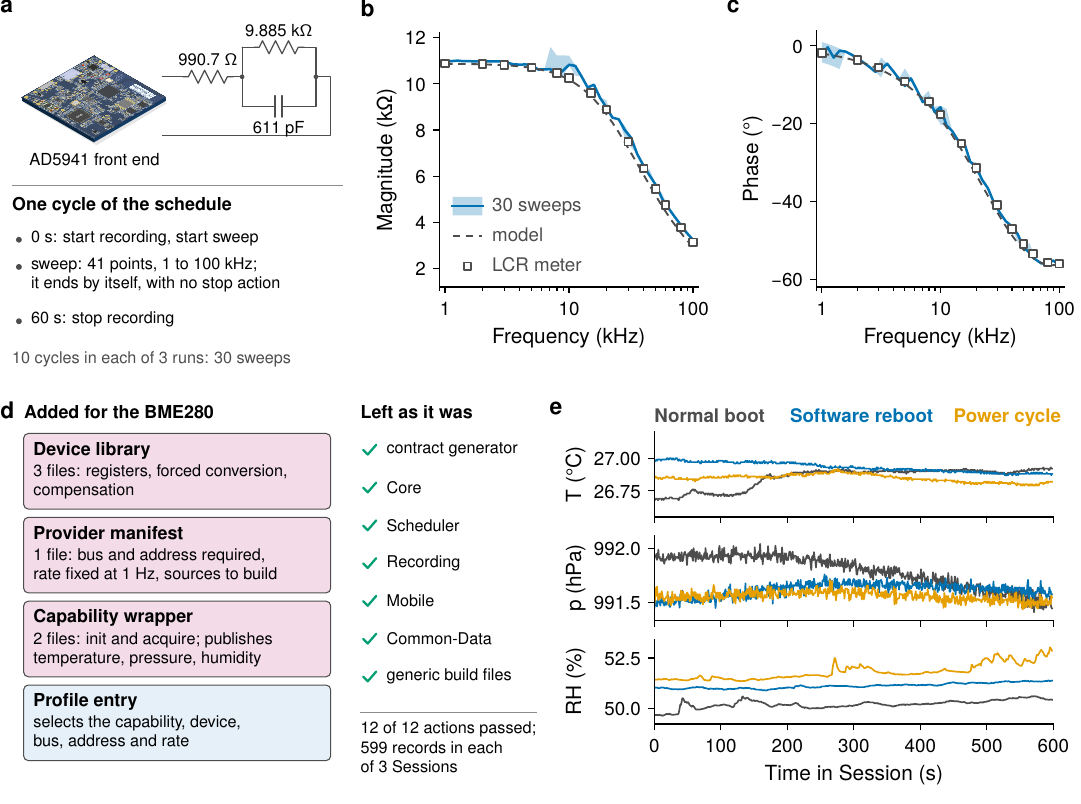}}
\caption{\textbf{A finite measurement and a new sensor family use the same services.} \textbf{a}, Impedance sweeps of a known load with the AD5941 front end: a resistor in series with a parallel resistor and capacitor (component values measured with an LCR meter). The sweep is started once per cycle and ends by itself. \textbf{b}, \textbf{c}, Magnitude (\textbf{b}) and phase (\textbf{c}) of 30 sweeps at 41 frequencies: mean (line) and range (band), the response calculated from the component values (dashed) and an LCR-meter measurement of the assembled network (squares). \textbf{d}, Integration of a BME280 environmental sensor after the extension interface was frozen: what was added and what was left unchanged. \textbf{e}, Temperature ($T$), pressure ($p$) and relative humidity (RH) recorded at \SI{1}{\hertz} for \SI{600}{\second} after a normal boot, a software reboot and a power cycle (599 records each).}
\label{fig:extend}
\end{figure*}

\subsection*{A finite impedance sweep uses the same services}

Periodic sensing is the simple case. To test a measurement that starts once and ends by itself, we used the AD5941 front end for electrochemical impedance spectroscopy (EIS) of a resistor in series with a parallel resistor and capacitor (Fig.~\ref{fig:extend}a). In each \SI{60}{\second} cycle the schedule opened a recording and started a sweep of 41 frequencies from \SIrange{1}{100}{\kilo\hertz}; no stop was scheduled for the sweep. The capability handled interrupts, the sequencer and completion internally and published one structured record per frequency, which Recording stored as a source-driven group. All 90 actions in 30 cycles passed, and every Session held its 41 records.

Across the 30 sweeps, the magnitude at a given frequency varied with a median coefficient of variation of 0.063\% (90th percentile 2.0\%, maximum 3.9\%). The mean spectrum differed from an LCR-meter measurement of the same network by 2.2\% in magnitude and \SI{0.68}{\degree} in phase on average over 14 frequencies, and from the response calculated from the component values by 4.1\% and \SI{1.4}{\degree} (Fig.~\ref{fig:extend}b,c). The assembly was not de-embedded, so this is a functional check on a known load and not impedance metrology.

\subsection*{A new sensor family fitted the frozen extension interface}

Wearable research keeps producing sensors that a platform was not written for, such as organic oximeter arrays and printed sweat-rate sensors \cite{khan2018oximeter,islam2025printedsweat}, so a framework has to accept new devices without changes to its core. The interface for adding devices, called provider-v1, was frozen before this test. We then integrated a Bosch BME280, a sensor of a kind the framework did not support, as a new environmental capability (Fig.~\ref{fig:extend}d). The integration consisted of six new files: a device library, a provider manifest that declares the required resources, the allowed rate and the build needs, and a wrapper that implements initialization and acquisition and publishes temperature, pressure and humidity as one record. Nothing was changed in the contract generator, the core, the scheduler, Recording, Mobile, Common-Data or the generic build files; a comparison with the repository state before the integration confirms this (Supplementary Note~2 and Supplementary Table~S16).

The same firmware then ran a \SI{600}{\second} recording after a normal boot, a software reboot and a power cycle. All 12 actions passed, each Session held 599 records, and all 5,391 values matched after decoding (Fig.~\ref{fig:extend}e and Supplementary Table~S14). The developers of the framework did this work, so the result tests the extension interface and not how easily a newcomer could use it. Devices that need new kinds of resources or timing may still require changes to the framework. The AD5941 was such a case earlier in development: its shared device state, interrupt-driven servicing and finite sequences shaped the interface before it was frozen (Supplementary Note~3).

\begin{figure*}[tp]
\noindent\makebox[\textwidth][c]{\includegraphics[width=183mm]{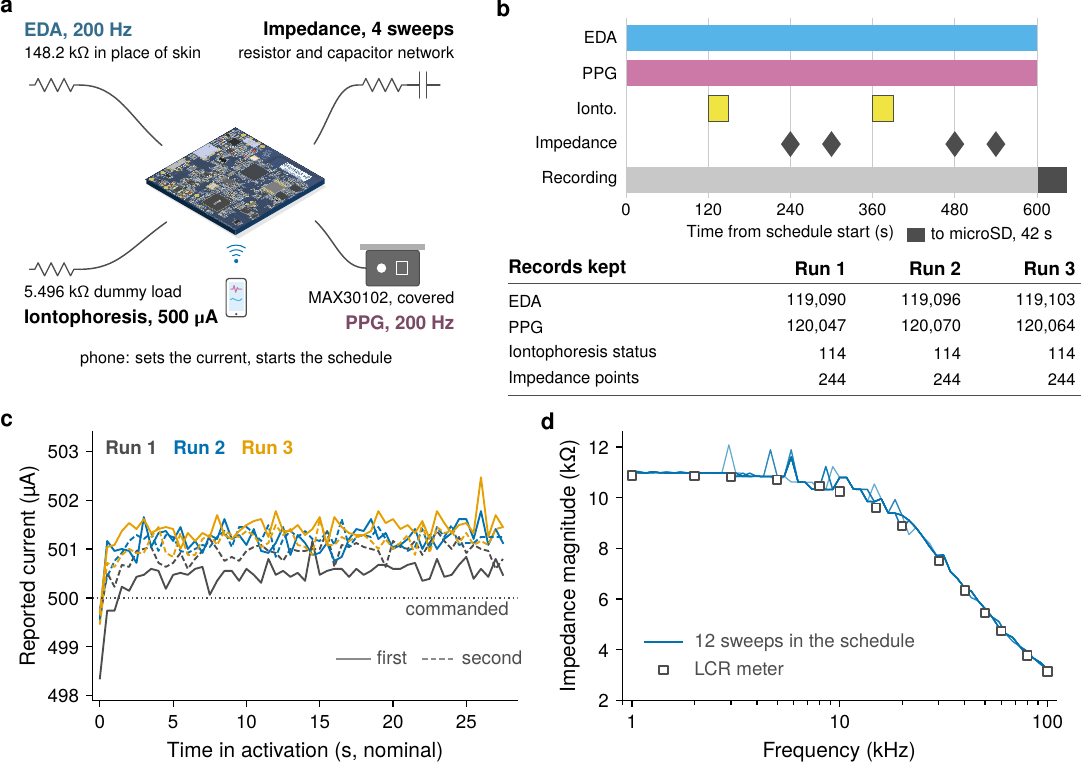}}
\caption{\textbf{All functions in one schedule that runs on the device.} \textbf{a}, Bench arrangement. Resistors stood in for skin and for the iontophoresis load, a resistor and capacitor network for an electrochemical cell, and the optical sensor faced a covered surface. \textbf{b}, The \SI{600}{\second} schedule at its programmed times, and the records kept in each of three runs. Diamonds mark the start of impedance sweeps, whose duration was not recorded. The dark segment is the recording stop. \textbf{c}, Current reported by the device during the six \SI{30}{\second} iontophoresis activations. Time is the record index at the nominal \SI{2}{\hertz} status rate; the current was not measured independently. \textbf{d}, The 12 impedance sweeps (61 frequencies each) recorded inside the schedule, with the LCR-meter measurement of the same network.}
\label{fig:fullload}
\end{figure*}

\subsection*{One schedule runs sensing, stimulation and impedance together}

Finally we combined the functions in one experiment (Fig.~\ref{fig:fullload}a). EDA and PPG ran at \SI{200}{\hertz} for \SI{600}{\second}. Iontophoresis at \SI{500}{\micro\ampere} was delivered twice for \SI{30}{\second} into a \SI{5.496}{\kilo\ohm} resistor, and four 61-point impedance sweeps ran between and after the stimulation periods. A phone set the current and the duration and started the schedule, which then ran on the device, and the recording went to NOR flash and microSD. Test loads stood in for skin and electrodes. We ran the schedule three times.

All 42 actions passed (Fig.~\ref{fig:fullload}b). The recording start took about \SI{1.1}{\second} and delayed the two sensor starts that followed it; the other 36 actions were dispatched within \SI{3}{\milli\second} of plan. The Sessions held 357,289 EDA records, 360,181 PPG records, 342 iontophoresis status records and 732 impedance points, and all 1,803,503 stored values matched after independent decoding (Supplementary Table~S13). During stimulation the device reported \SI{501.0 \pm 0.4}{\micro\ampere} (336 status records; Fig.~\ref{fig:fullload}c). No external meter was in the circuit. The twelve sweeps followed the LCR-meter reference (Fig.~\ref{fig:fullload}d).

Relative to the interval between sensor start and stop, the counts corresponded to \SI{198.861 \pm 0.012}{\hertz} for EDA and \SI{200.472 \pm 0.006}{\hertz} for PPG ($n = 3$). The EDA stream was 677 to 690 records (0.57 to 0.58\%) short of \SI{200}{\hertz} over that interval, a larger relative shortfall than in the experiments without stimulation and impedance sweeps (0.11 to 0.32\%, the one low window excepted). We could not determine from the recordings whether these are missed timer deadlines, and if so during which activity. The final recording stop took \SI{41.84 \pm 0.19}{\second}. It came after sensing had ended and consists mostly of moving the Session to microSD.

Table~\ref{tab:summary} summarizes the experiments.

{\renewcommand{\arraystretch}{1.2}
\begin{table*}[t]
\centering
\caption{Summary of the evaluation. Actions are scheduled actions that reported success, out of those executed; the sustained experiment logged only overall results. Values are stored scalar values for which independent decoding of the binary files matched the exported tables. Rates are mean $\pm$ s.d. over Sessions.}
\label{tab:summary}
\small
\setlength{\tabcolsep}{4pt}
\begin{tabular}{@{}llrrrl@{}}
\toprule
\textbf{Experiment} & \textbf{What ran} & \textbf{Sessions} & \textbf{Actions} & \textbf{Values matched} & \textbf{Effective rate (Hz)} \\
\midrule
Sustained (E5) & EDA and PPG, \SI{600}{\second} & 3 & 18 configured & 1,437,318 & \num{199.709 \pm 0.109}; \num{200.244 \pm 0.105} \\
Repeated cycles (E6) & EDA and PPG, 30 cycles & 30 & 210 of 210 & 1,423,379 & \num{199.450 \pm 0.041}; \num{199.987 \pm 0.045} \\
Multi-rate (E7) & Two EDA, one temperature sensor & 30 & 78 of 78 & 722,746 & \num{199.338 \pm 0.612}; \num{3.982 \pm 0.014} \\
New sensor (E8) & BME280, \SI{600}{\second} & 3 & 12 of 12 & 5,391 & 0.9986 \\
Finite sweep (E9) & AD5941 impedance, 41 points & 30 & 90 of 90 & 17,220 & one sweep per cycle \\
Full load (E11) & All functions, with phone control & 3 & 42 of 42 & 1,803,503 & \num{198.861 \pm 0.012}; \num{200.472 \pm 0.006} \\
\midrule
Build rejection (E10) & One valid, nine invalid configurations & \multicolumn{4}{l}{valid: three images built; invalid: 9 of 9 stopped before compilation} \\
Composition cost (E1 to E4) & Four builds of one experiment & \multicolumn{4}{l}{framework: +\SI{47.7}{\kilo\byte} flash, +\SI{45.6}{\kilo\byte} RAM; PPG: +\SI{13.3}{\kilo\byte}, +\SI{7.2}{\kilo\byte}, 56 lines} \\
\bottomrule
\end{tabular}
\end{table*}
}

\section*{Discussion}\label{sec:discussion}

Mentaid OS moves the integration of a wearable experiment from firmware code to three declarations that are checked before the device is flashed. In the experiments reported here, the same build path and the same runtime produced firmware for periodic sensing at two rates, for two instances of one capability, for a finite electrochemical measurement, for stimulation and for all of these together. A second sensor was added to an experiment with 56 lines of configuration and no C.

None of the mechanisms is new by itself. Static composition of embedded components, model-driven generation, declarative firmware configuration and automation that runs on the device all predate this work \cite{levis2005tinyos,harrand2016thingml,banbury2023edgeimpulse,esphomeArchitecture2026}, and ESPHome in particular validates a declarative description and builds firmware from it. The difference lies in what is composed. Mentaid OS takes as its unit a research experiment: capability and device bindings, typed data paths to recording and to a phone, services with independent lifecycles and a timeline, resolved together. Its checks across contracts make that unit concrete. An unknown schedule target, a phone binding without a stream and a scheduled recording that is disabled are errors of the experiment and not of any one component. We do not claim that other frameworks could not implement equivalent checks (Supplementary Note~4 and Supplementary Table~S17).

The choice has costs. An image is specific to an experiment, so a change in what is connected to what requires a new build, and capabilities cannot be replaced at run time. For one workload the framework took \SI{48}{\kilo\byte} of flash and \SI{46}{\kilo\byte} of RAM more than a hand-written equivalent, about 5\% and 10\% of the application core. Generic orchestration also has timing consequences. The scheduler runs actions serially, a recording stop that moves data to microSD can take tens of seconds, and an action planned behind it waits. The delay is predictable, as Fig.~\ref{fig:schedule}c shows, but an experimenter has to design around it.

The evidence has limits. All tests ran on one board family with Zephyr, so portability to other microcontrollers or operating systems is not shown. Timing results are counts over Sessions. Per-sample jitter and worst-case execution time were not measured, and the cause of the EDA shortfall, which was largest under full load, was not determined. The nine rejected configurations are examples. Some experiments disabled the phone link to isolate acquisition, the full-load schedule did not overlap stimulation with impedance sweeps, and reconnection of a phone was not tested. Stimulation current was reported by the device and not measured independently, on a resistor and not on skin; current limits and termination for use on skin must not rely on the scheduler. Recovery of interrupted Sessions was not evaluated. The device has no battery-backed clock, so absolute time requires synchronization. Finally, the configuration counts describe structure. We did not study how long researchers take to learn or use the contracts.

These limits set the next steps: deadline counters for each trigger and sample timestamps in the recordings, finalization that does not block the scheduler, a second board, a usability study with researchers who did not write the framework, and experiments with participants under an approved protocol. The firmware for each of those experiments would be produced in the same way, from three contracts.

\section*{Methods}\label{sec:methods}
\small

\subsection*{\small Hardware and build environment}

All experiments used Mentaid v2, a \SI{40}{\milli\meter} by \SI{40}{\milli\meter} research board designed by the authors around a dual-core Nordic nRF5340 (Supplementary Fig.~S1). The application core (\SI{1}{\mebi\byte} flash, \SI{448}{\kibi\byte} RAM) runs Mentaid OS; the network core (\SI{256}{\kibi\byte} flash, \SI{64}{\kibi\byte} RAM) runs the Bluetooth Low Energy controller. The board carries an AD5941 electrochemical front end, an AD5593R converter used for the EDA front end and the iontophoresis driver, an \SI{8}{\mega\byte} MX25R6435F NOR flash and a microSD socket. Two add-on configurations were used: a card with a MAXM86161 optical sensor and EDA pads, and a pin-expander breakout for external I\textsuperscript{2}C devices (MAX30102, TMP118, BME280) and known loads. Firmware was built for the \cn{mentaid\_v2/nrf5340/cpuapp} target with nRF Connect SDK v3.4.0 and Zephyr v4.4.0, with the same toolchain and from a clean build directory in every case.

\subsection*{\small Contracts and build tools}

The three contracts are JSONC files. The build tools, written in Python, remove comments, parse the result as JSON, apply defaults and enforce the rules of each contract. Profile validation covers supported capabilities and devices, attachment resources, acquisition parameters, triggers, execution queues, storage resources and platform constraints. Cross-contract validation verifies that referenced identities, operations, services and scheduling prerequisites exist and are enabled. Resource resolution maps capabilities and devices to implementations and to the physical attachments of the board. The stages run in order and report the first error.

Generation produces \cn{mentaid\_runtime.c} and \cn{mentaid\_runtime.h} (instance records, lifecycle and data bindings), \cn{mentaid\_profile.conf} (Kconfig selections), \cn{mentaid\_modules.cmake} (selection of capability, processing and device sources) and \cn{mentaid\_recording\_layout.h} (record layout), with corresponding tables, overlays and Sysbuild settings for the Mobile service, the scheduler and the board. Zephyr's CMake, Kconfig and Devicetree mechanisms then build the images. Code for reboot, mode management, command routing and supervision is shared by all builds; Recording, storage, USB transport and watchdog support are included by configuration. Supplementary Listings~S1 to S7 show contract excerpts and a generated binding.

\subsection*{\small Runtime}

Each capability implementation supplies a table of operations (\cn{init}, \cn{configure}, \cn{start}, \cn{stop} and optional \cn{acquire}) that the generated instance record points to. The \cn{acquire} operation is optional because devices driven by interrupts, first-in-first-out buffers or finite sequences publish data without common dispatch. Bounded stimulation uses a timed stop owned by the instance, and the iontophoresis implementation can invoke the same stop when the measured current violates its acceptance policy.

Each queue named in a Profile maps to a Zephyr work queue with the stack size and priority of the system work queue. Periodic triggers use kernel timers that release timestamped work outside interrupt context. A trigger without a declared queue receives its own; one queue cannot serve two triggers. Events from data-ready lines are buffered with a bound (Supplementary Table~S3).

Common-Data registers descriptors, validates payloads and calls matching consumers synchronously with a view of the payload that is valid during the call. Consumers copy what they keep. Recording accepts records into a bounded queue of its own for asynchronous storage. A failing consumer is counted and does not cancel delivery to the others.

\subsection*{\small Recording, metadata and storage}

Recording groups selected data products by cadence. Field order in the Profile sets the order in the record, and declared types and counts set the widths. Each group produces one stream and one file per Session. Records are packed continuously, least significant bit first, and the stream is not self-describing. Session metadata (format version 3) gives time boundaries from device uptime, groups, cadence or source-driven timing, ordered outputs, types, record widths, valid bit counts and record counts.

A Session Manager owns Session identity, boundaries, metadata and recovery; a Recording Manager owns encoding, writing, counts, checkpoints and rotation; a Storage Manager and platform back ends own mounting and file access. With a secondary store enabled, immutable parts of a recording are copied to temporary objects on microSD, synchronized, committed under their final names and then reclaimed from NOR flash, when a configured interval or size is reached and when the Session ends.

\subsection*{\small Adding a device}

A provider-v1 integration supplies three things: a manifest that declares resources, cadence limits, parameters and build needs; a function that converts the generated binding into the context of one instance; and the table of operations (Supplementary Table~S4). Supplementary Notes~1 and 2 give the MAX30102 and BME280 integrations in full.

\subsection*{\small Experiments}

Experiments are indexed E1 to E11 in the supplementary archive (Supplementary Table~S1). No human participants were involved. EDA inputs were connected to fixed resistors, optical sensors faced a covered surface, and iontophoresis drove an isolated resistor.

\textbf{Composition cost (E1 to E4).} Rz integrates a \SI{200}{\hertz} EDA workload with recording, storage and the phone link by hand in a single Zephyr application. Rm realizes the same functions from contracts without firmware update; M1 enables update over USB (MCUboot, \SI{40364}{\byte} in a \SI{76}{\kibi\byte} partition, application region \SI{466608}{\byte}); M2 adds a \SI{200}{\hertz} MAXM86161 PPG capability with recording, phone stream and control. Memory use was read from the linker output. Lines were counted without blank lines and comments.

\textbf{Scheduling (E5, E6).} EDA and MAXM86161 PPG ran at \SI{200}{\hertz} with the phone link disabled, after flashing, after a software reset and after a power cycle. E5 recorded one \SI{600}{\second} window per execution with summary reporting, which logs overall results and not the status of each action. E6 ran ten \SI{80}{\second} cycles per execution with detailed reporting of planned and actual dispatch times, durations and result codes. Recordings went to NOR flash with archival to microSD.

\textbf{Multi-rate acquisition (E7).} Two EDA instances (on-board and external AD5593R) shared a \SI{200}{\hertz} timer trigger and used separate queues; an external TMP118 ran at \SI{4}{\hertz} on the I\textsuperscript{2}C bus of the external EDA instance. Ten \SI{60}{\second} windows were recorded per execution to NOR flash, in three executions.

\textbf{New sensor (E8).} The BME280 was first exercised through its device library in a standalone Zephyr application (address \cn{0x76}) and then integrated as described. Each of three executions started the capability, waited \SI{10}{\second}, recorded for \SI{600}{\second} at \SI{1}{\hertz} and stopped.

\textbf{Impedance sweep (E9).} The AD5941 measured a network of \SI{990.7}{\ohm} in series with \SI{9.885}{\kilo\ohm} in parallel with \SI{611}{\pico\farad}, with \SI{15}{\milli\volt} peak-to-peak excitation and no d.c. bias, at 41 logarithmically spaced frequencies. Component values were measured with a Keysight E4980AL LCR meter (capacitance at \SI{1}{\kilo\hertz}). The same meter measured the assembled network at 14 frequencies and \SI{5.3}{\milli\volt} r.m.s. Mean real and imaginary parts of the 30 sweeps were interpolated on a logarithmic frequency axis to the meter's frequencies.

\textbf{Build-time rejection (E10).} P0 and N1 to N9 were built with the same Sysbuild invocation. The archive holds the baseline, the build logs and reconstructed inputs for the nine cases; the reconstructed inputs were not built again.

\textbf{Full load (E11).} EDA used a \SI{148.2}{\kilo\ohm} resistor and iontophoresis a separate \SI{5.496}{\kilo\ohm} resistor, both measured with a Keysight 34470A multimeter. PPG used an external MAX30102, because the breakout needed for the known loads does not accept the MAXM86161 card. Before each run the phone set \SI{500}{\micro\ampere} and \SI{30}{\second} and started the schedule. Iontophoresis started at 120 and \SI{360}{\second}, with redundant stops at 155 and \SI{395}{\second}; sweeps of 61 points started at 240, 300, 480 and \SI{540}{\second}; sensing stopped at \SI{600}{\second} and recording at \SI{602}{\second}. Status records of the iontophoresis capability are published at a nominal \SI{2}{\hertz} (57 per activation, 56 of them with current on).

\subsection*{\small Data extraction and consistency check}

DeviceBench, a utility written for this platform, decodes the binary files with the Session metadata and exports tables. The analysis notebooks decode the same binary files independently and compare every value with the export. Agreement shows that extraction is consistent for the stored representation. It says nothing about sensor accuracy or sample timing. Exported times of periodic groups are derived from the nominal rate.

\subsection*{\small Effective rate and statistics}

The effective rate of a periodic stream is the number of retained records divided by the interval in which sensing and recording were both active. For E1 to E7 this is the Session duration from device uptime, because sensing started before and stopped after the recording. For E11 it is the interval between the dispatch of the sensor start and stop. Values are mean $\pm$ sample standard deviation or medians, as stated. Windows and cycles are nested within three executions and are not independent replicates. No observation was excluded.

\subsection*{\small Generative AI tools in software development}

Generative AI tools supported code generation, refactoring, debugging and test development for the firmware and the build tools. Developers reviewed and integrated the implementations, which were evaluated through builds, automated tests and hardware validation. Architecture decisions, experimental methods, evaluation criteria and interpretation remained the authors' responsibility.

\section*{\small CRediT authorship contribution statement}

\textbf{Thilina S. Ambagahawaththa:} Conceptualization, Methodology, Software, Investigation, Formal analysis, Writing -- original draft, Writing -- review \& editing. \textbf{Yasser Khan:} Conceptualization, Supervision, Funding acquisition, Writing -- original draft, Writing -- review \& editing.

\section*{\small Declaration of competing interest}

The authors declare that they have no known competing financial interests or personal relationships that could have appeared to influence the work reported in this paper.

\section*{\small Data availability}

The configurations, recordings, metadata, logs and analysis notebooks of experiments E1 to E11 are provided with this submission as a supplementary archive. Source data for Figs.~4 to 7 are provided as tables. The code is available from the corresponding author upon request.

\section*{\small Acknowledgements}

This work was supported by the National Institutes of Health [grant number R61MH135407]. The funder played no role in study design, data collection, analysis and interpretation of data, or the writing of this manuscript.

\section*{\small Declaration of generative AI and AI-assisted technologies in the manuscript preparation process}

During the preparation of this work the authors used ChatGPT (OpenAI) and Claude (Anthropic) in order to assist with drafting and editing the text, with the organization of the manuscript and the supplementary documentation, and with the preparation of the figures and of the scripts that plot them from the archived data. After using these tools, the authors reviewed and edited the content as needed and take full responsibility for the content of the published article.

\section*{\small Appendix A. Supplementary data}

Supplementary material related to this article is provided with the submission: a Supplementary Information file (Sections~S1 to S12, Notes~1 to 4, Figs.~S1 and S2, Tables~S1 to S17 and Listings~S1 to S13) and a supplementary archive with the configurations, recordings, metadata, logs and analysis notebooks of experiments E1 to E11.

\small
\bibliographystyle{unsrt}
\bibliography{references}

\end{document}